\documentclass[12pt,psfig]{article}
\usepackage{amsmath,amsthm,amsfonts}
\usepackage{graphicx}
\usepackage{hyperref}
\usepackage{array}
\usepackage{amssymb}
\usepackage{amsmath,amsthm}
\usepackage{amsfonts}
\usepackage{graphicx}
\usepackage{graphics}
\numberwithin{equation}{section}

\usepackage{hyperref}

\begin{document}
\begin{center}\Large\textbf{Graviton Scattering
from a D$p$-brane with Background and Internal Fields}
\end{center}
\vspace{0.75cm}
\begin{center}
{\large Akbar Khadem-Rabbani and
\large Davoud Kamani\footnote{Corresponding author}}
\end{center}

\begin{center}
\textsl{\small{Physics Department, Amirkabir University of
Technology (Tehran Polytechnic)\\
P.O.Box: 15875-4413, Tehran, Iran\\
e-mails: rabbani89@aut.ac.ir, kamani@aut.ac.ir \\}}
\end{center}
\vspace{0.5cm}

\begin{abstract}

In the framework of the bosonic string theory,
we investigate the scattering of the graviton
state from a static $Dp$-brane. The brane has
been dressed with a $U(1)$ internal gauge potential
and the Kalb-Ramond background field. We employ the operator
formalism and the boundary state method to compute
the tree-level scattering amplitude. The resultant
amplitude depends on the brane dimension, external
momenta, polarization tensors, internal and background fields.
The zero-slope limit of the amplitude will also be discussed.

\end{abstract}


\newpage
\section{Introduction}

Various properties of the D-branes and strings
can be explored via the following scatterings:
string-string, string-brane and brane-brane.
The brane-brane scattering
is extremely complicated \cite{1}.
The development of the non-perturbative
string theory revealed that the scattering is
related to both the string-string collisions
\cite{2}, \cite{3},
and the closed strings scattering from the D-branes
\cite{4}-\cite{17}. Thus, the string-brane scattering
obviously gives a notable insight on
the string theory at the non-perturbative level.
Besides, the string-brane scattering provides
keys for understanding some basic phenomena
such as the sizes of the strings and branes.
In addition, one of the essential tools for extracting some
terms of a D-brane effective action is the
amplitude of scattering of a closed string from that
target D-brane \cite{6}-\cite{11}.

On the other hand, there are boundary states
which describe the D-branes.
A boundary state strictly reflects all physical properties
of the associated D-brane. In fact, it
is a generalized closed string state
and includes all string modes. Therefore,
this state elucidates that a
D-brane is a source for absorbing and emitting all closed
string states. Hence, this satisfactory formalism
has been widely employed for diverse configurations
of the D-branes \cite{18}-\cite{34},
and also for the scattering of closed strings from the
D-branes \cite{1}-\cite{17}.

In this paper, we consider the elastic
scattering of the graviton state, which is a particular
massless closed string state, from a single
D$p$-brane. The target brane is static,
and has been dressed with the Kalb-Ramond field and a
$U(1)$ internal gauge potential. A D-brane naturally
contains the massless excitations of open strings,
which appear as a $U(1)$ gauge field on its worldvolume.
Besides, it simultaneously couples to the
massless closed-string sector.
In addition, since the effective D-brane dynamics depends
on the gauge invariant combination $\mathcal{F}_{\alpha\beta}
= F_{\alpha\beta} - B_{\alpha\beta}$,
it provides a natural and a physically
motivated description of a dressed Dp-brane. Furthermore,
employing the graviton as a massless probe enables us to
investigate how these background fields modify the
gravitational interactions and allows us
to extract the induced stringy corrections
to the D-brane effective action. For achieving
this, we employ the boundary state formalism and
the operator method in the bosonic string framework.
We have adopted the bosonic string framework because
it sufficiency reveals the essential
features of the graviton-brane scattering, and
also keeps transparency of the analysis.
It allows us to receive the main results
by avoiding the complexity of the superstring
calculations.

Although our work follows the general boundary
state and operator formalism, developed in earlier
literature, the present study focuses specifically
on the elastic graviton scattering from a single
static D$p$-brane dressed with the background
fields. Accordingly, the existing formalism has
been carefully adapted to this particular physical
configuration. In addition to the
physical properties of the graviton-brane-graviton
system, the structural characteristics of the D-branes
will also be revealed.

In fact, the background and internal fields completely
influence the scattering process. In addition,
since the graviton is the candidate of the quantum
mediator of the gravitational force, it provides a natural
probe of the effective geometry and dynamics of D-branes.
Its vertex operator has the conformal dimension $(1,1)$,
preserving the worldsheet conformal symmetry and
ensuring consistency of the scattering process.
Besides, since the graviton state is massless, the gauge
invariance and symmetric nature of its polarization
tensor not only guarantee the consistency of
the resulting string scattering amplitude but
also extremely simplify its tensor structure.
Thus, the scattering of the graviton state from
a Dp-brane, in the presence of the background
and internal fields, stimulated and motivated
us to consider this system.

The precise evaluation of the scattering amplitude
establishes a theoretical foundation with
potential implications for the non-commutative
geometry and string cosmology, which we shall
discuss.

The organization of this paper is as follows. In
section 2, we introduce a boundary state which is
corresponding to a static D$p$-brane
with the internal and background fields.
In subsection 3.1, we provide a short
review of the operator
formalism for scattering of many closed strings
from a D$p$-brane. In subsection 3.2, we
compute the scattering amplitude of the graviton state
from the dressed target D$p$-brane.
In subsection 3.3, we calculate the zero slope limit
of the scattering amplitude. In subsection 3.4,
we introduce relation to the DBI effective
action to some extent.
In section 4, we discuss the connection
between the worldsheet conformal invariance,
the vanishing of the beta functions,
and the Dirac-Born-Infeld (DBI) effective
action. Finally, section 5 is devoted to
the outcomes and conclusions.

\section{The corresponding boundary state
of a dressed D$p$-brane}

Before proceeding with the derivation,
let us briefly motivate our
technical setup. A D-brane naturally
supports the massless excitations of
open strings, which appear as a $U(1)$
gauge field on its worldvolume. In
addition, it couples to the massless
closed string sector, including the
Kalb-Ramond field. Since the effective
brane dynamics depends on the
gauge-invariant combination
$ \mathcal{F}_{\alpha\beta}
= F_{\alpha\beta}-B_{\alpha\beta} $ ,
incorporating both the internal gauge potential
and the background Kalb-Ramond
field, it provides a natural and a physically
motivated description of a dressed
D$p$-brane. Besides, considering
a static single D$p$-brane
configuration separates the effects of
the background fields and allows us to
extract structural properties, such as
the effective thickness of the brane,
without introducing additional kinematics complications.

For calculating the boundary state, associated with
a static-dressed D$p$-brane, with the background
and internal fields, we start with the following
closed string action
\begin{eqnarray}
\label{2.1}
S=&-&\frac{1}{4\pi\alpha'}\int_{\Sigma}
{\rm d}^2\sigma
\left(\sqrt{-g} g^{ab}G_{\mu\nu} \partial_{a}X^\mu
\partial_b X^{\nu} +\epsilon^{ab}B_{\mu\nu}
\partial_a X^{\mu}\partial_b X^{\nu}\right)
\nonumber\\
&+& \frac{1}{2\pi\alpha'}\int_{\partial\Sigma}{\rm d}\sigma
A_{\alpha}\, \partial_\sigma X^{\alpha}~, \label{Eq. 2.1}
\end{eqnarray}
where $\Sigma$ and $\partial\Sigma$ represent the
worldsheet of the closed string
and its boundary, respectively.
The set $\{x^{\alpha}|\alpha=0,1,\cdots,p\}$ indicates the
directions along the worldvolume of the D$p$-brane.
The tensors $G_{\mu\nu}$ and $g_{ab}$ are the metrics
of the spacetime and string worldsheet.
We apply the flat worldsheet and spacetime.
The spacetime metric is
$G_{\mu\nu}=\eta_{\mu\nu} ={\rm diag}(-1,1,\cdots,1 )$.
For the $U(1)$ gauge potential, which lives in the
worldvolume of the brane, we employ the attractive
gauge $A_{\alpha} =-\frac{1}{2}F_{\alpha \beta}X^{\beta}$
with the constant field strength $F_{\alpha \beta}$.
Besides, we utilize a constant anti-symmetric
(Kalb-Ramond) field $B_{\mu\nu}$.

The vanishing of the action variation gives the
equation of motion, and also the boundary state
equations as in the following
\begin{eqnarray}
\label{2.2}
&~&\left(\mathcal{\eta}_{\alpha\beta}
\partial_{\tau}X^{\beta}+ \mathcal{F}_{\alpha\beta}
\partial_\sigma X^{\beta}
-B_{\alpha i}\partial_\sigma X^i
\right)_{\tau=0}|B_x\rangle=0~,
\nonumber\\
&~&\left(X^i-y^i\right)_{\tau=0}|B_x\rangle=0~,
\end{eqnarray}
where $\mathcal{F}_{\alpha\beta} = F_{\alpha\beta}
- B_{\alpha\beta}$ denotes the total field strength.
The set
$\{x^i| i = p+1, \cdots, d-1\}$ characterizes
the vertical coordinates to the worldvolume of the
brane, and the parameters
$\{y^i|i = p+1, \cdots,d-1\}$ represent the location
of the brane in the transverse directions.
According to the second equation of \eqref{2.2},
the third term of the first equation clearly vanishes.

The solution of the equation of motion
$(\partial^2_\tau - \partial^2_\sigma)X^\mu
(\sigma , \tau)=0$,
is given by
\begin{eqnarray}
X^\mu (\sigma , \tau)=x^\mu+2\alpha'p^\mu
\tau+\frac{i}{2}\sqrt{2\alpha'}
\sum_{m\neq 0}\frac{1}{m}
\left(\alpha_m^{\mu}
e^{-2im(\tau-\sigma)}+\tilde{\alpha}_m^\mu
e^{-2im(\tau+\sigma)}\right).
\nonumber
\end{eqnarray}
Introducing this solution into Eqs. \eqref{2.2}
rewrites these equations in terms of the oscillators
and zero modes of the closed string.
The resultant equations possess the product solution
$|B_x\rangle=|B\rangle^{(0)} \otimes|B\rangle^{\rm (osc)}$.
The partial boundary states have the forms
\begin{eqnarray}
|B\rangle^{(0)}&=&\frac{T_p}{2}
\prod^{d-1}_{i=p+1} \delta \left({x}^{i}-y^{i}\right)
|p^i=0\rangle \prod^{p}_{\alpha = 0}|p^{\alpha}=0\rangle ~,
\label{2.3}
\end{eqnarray}
\begin{eqnarray}
|B\rangle^{({\rm osc})}
&=&\sqrt{-\det{M}}\exp\left[{-\sum_{m=1}^{\infty}
\left(\frac{1}{m}\alpha_{-m}^{\mu}S_{\mu\nu}
\tilde{\alpha}_{-m}^{\nu}\right)}\right]
|0\rangle_\alpha \otimes |0\rangle_{\tilde{\alpha}}~,
\label{2.4}
\end{eqnarray}
where the brane tension is $T_p$,
and the matrix $S_{\mu\nu}$ has the feature
\begin{eqnarray}
    S_{\mu\nu}&=&\left( (M^{-1}
    N)_{\alpha\beta},-\delta_{ij}\right),
    \nonumber\\
    M_{\alpha\beta}&=&\eta_{\alpha\beta}
    - \mathcal{F}_{\alpha\beta},
    \nonumber\\
    N_{\alpha\beta}&=&\eta_{\alpha\beta}
    +\mathcal{F}_{\alpha\beta}. \label{Eq. 2.5}
\end{eqnarray}
The solution (\ref{2.4}) has been
obtained through the coherent state method.

We shall explicitly apply the covariant formulation.
This formalism obviously elaborates that the conformal
ghosts should be also taken into account.
Thus, we shall use the total boundary state
\begin{equation}
|B \rangle = |B\rangle^{(0)} \otimes|B\rangle^{\rm (osc)}
\otimes |B \rangle^{\rm (gh)},
\nonumber
\end{equation}
where the ghost part has the following form \cite{35},
\begin{equation}
|B\rangle^{\rm (gh)}=\exp{\left[\sum_{m=1}^{\infty}
(c_{-m}\tilde{b}_{-m}
-b_{-m} \tilde{c}_{-m})\right]}\frac{c_0+\tilde{c}_0}{2}
|q=1\rangle|\tilde{q}=1\rangle~.
\label{equ.2.6}
\end{equation}
This state completely is independent of the internal
and background fields.

\section{Scattering amplitude}

\subsection{Many strings scattering from a D$p$-brane}

Each D-brane obviously couples to all closed string
states via its boundary state.
Therefore, a brane acts as an adequate source (sink) for
emitting (absorbing) any closed string.
The source-sink property of the
branes dedicates an essential role to them
in the string-brane scatterings.

For obtaining the on-shell scattering amplitude of
the closed strings from a brane
one should compute the overlap of
the boundary state, corresponding to
the target brane, and outgoing states via the
vertex operators and closed string propagator.
Thus, the tree-level amplitude of scattering
of ``$n + 2$'' closed strings from one D$p$-brane
is given by \cite{6}-\cite{11},
\begin{eqnarray}
\mathcal{A}=\langle V|c_{-1}\tilde{c}_{-1}
\int {\rm d}^{2}z\int {\rm d}^{2}z_{1}
\mathcal{V}_{1}(z_{1},\bar{z}_{1})
\cdots \int {\rm d}^{2} z_{n}
\mathcal{V}_{n}(z_{n},\bar{z}_{n})
\mathcal{V}'(z,\bar{z})
(b_{0}+\tilde{b}_{0})\mathcal{D}|B\rangle,
\end{eqnarray}
where $\mathcal{D}$ represents the closed string propagator.
All integral variables run over the upper
half-plane of the complex plane.
For removing the factor $(c_{0}+\tilde{c}_{0})/2$ of the
ghosts boundary state (\ref{equ.2.6}),
the ghost factor $b_{0}+\tilde{b}_{0}$
has been manually inserted.
The ghost modes $c_{-1}$ and ${\tilde c}_{-1}$
are also removed by the state (\ref{equ.2.6})
and the outgoing state. Hence, we are not worried
about the ghost parts of the scattering amplitude.

In fact, it is possible to relocate the
closed string propagator to the left
and consider its effect on the outgoing state. Hence, it
completely disappears from the
amplitude \cite{5}- \cite{7}.
Thus, we obtain the following suitable amplitude
which is free of the oscillators of the ghosts
\begin{eqnarray}
\mathcal{A}=\frac{\alpha'}{4 \pi}
\langle V_x|\int d^{2}z \int d^{2} z_{1}...
\int d^{2} z_{n} \mathcal{V}_{1}(z_{1},\bar{z}_{1})
\cdots\mathcal{V}_{n}(z_{n},\bar{z}_{n})
\mathcal{V}'(z,\bar{z})
|B\rangle^{(0)}\otimes|B\rangle^{({\rm osc})},
\end{eqnarray}
where the state $|V_x \rangle$ is the matter part of the
outgoing string. In this amplitude the ranges of all
integral variables are outside of the
unit circle, i.e. $|z_l|>1$, with
$z_l \in \{z, z_1, \cdots, z_n\}$.

We should note that from the point of view of
the effective theory (low-energy limit) a D-brane
is a massive-charged object. Therefore, the presence of
a brane in the system inevitably induces a curvature
into the spacetime. This implies that the scattering
amplitudes of the string-brane systems, which are
computed in the Minkowski spacetime, contain
information about the dynamics
in an effective curved spacetime \cite{2}, \cite{3}.

\subsection{The graviton elastic scattering from a
D$p$-brane}

Now we calculate the elastic scattering amplitude of
the graviton state from a single D$p$-brane.
Our computations will be in the $t$-channel.
Using the properties of the worldsheet duality,
one can conveniently recast the scattering amplitude
in the $s$-channel too. Note that the $t$-channel
case occurs when the vertex operators approach to
each other. When one of the vertex operators
approaches to the boundary of the worldsheet
the $s$-channel takes place.

The tree-level scattering amplitude
of the graviton state from our D$p$-brane
is given by
\begin{eqnarray}
&~& \mathcal{A}_{\rm G}=\frac{\alpha'}{4\pi}
\langle B_{\rm G}|V_{\rm G}^{(0,0)}(\zeta,k)
|B\rangle^{(0)}\otimes|B\rangle^{({\rm osc})}.
\label{Equ.3.3}
\end{eqnarray}
The vertex operator, corresponding to
this state in the (0,0) picture, is given by
\begin{eqnarray}
&~& V_{\rm G}^{(0,0)}(\zeta,k)=
\int_{|z|>1}{\rm d}^2 z
\mathcal{V}_{\rm G}^{(0,0)}(\zeta,k;z,{\bar z}),
\nonumber\\
&~& \mathcal{V}_{\rm G}^{(0,0)}(\zeta,k;z,{\bar z})
=\frac{{2}\kappa}{\pi \alpha'}
\zeta_{\mu\nu}\partial X^{\mu}
\bar{\partial} X^{\nu}e^{ik.X},
\label{Equ.3.4}
\end{eqnarray}
where $k$ is the momentum of the graviton and
$\zeta_{\mu\nu}$ shows its polarization tensor,
which is symmetric and traceless, i.e.
$\zeta_{\mu\nu}=\zeta_{\nu\mu}$ and
$\zeta^\mu_{\;\;\;\mu}=0$. Besides,
$\kappa = (2\pi)^{7/2}(\alpha')^2 g_s/\sqrt{2}$ represents
the gravitational constant, in which $g_s$ is the
string coupling. Since the graviton in the 26-dimensional
spacetime is massless, from now on we restrict ourselves
to the dimension $d=26$.

By introducing the state of the outgoing graviton
$|B_{\rm G}\rangle$ into
Eq. (\ref{Equ.3.3}), the amplitude takes the form
\begin{eqnarray}
\mathcal{A}_{\rm G}= \frac{\alpha'}{4\pi}
\langle \textbf{1}_x|\left(V^{(0,0)}_{\rm G}
(\zeta_{1},k_{1})\right)^{\dag}
V^{(0,0)}_{\rm G}(\zeta_{2},k_{2})
|B\rangle^{(0)}\otimes|B\rangle^{({\rm osc})},
\label{Equ.3.5}
\end{eqnarray}
where the state $|\textbf{1}_x\rangle$ is the matter part
of the total vacuum. The total vacuum is specified by
$|\textbf{1}\rangle=
|\textbf{1}_x\rangle \otimes|\textbf{1}_{\rm gh}\rangle$.
The amplitude (\ref{Equ.3.5}) explicitly describes
the physics of two closed strings which interact with
a single D$p$-brane.

Combination of Eqs. (\ref{Equ.3.4}) and (\ref{Equ.3.5})
yields
\begin{eqnarray}
\mathcal{A}_{\rm G}&=&
\frac{\kappa^{2}}{\pi^{3}\alpha'}
\zeta_{(1)\mu\nu}\zeta_{(2)\mu'\nu'}
\int {\rm d}^2 z_1\int {\rm d}^2 z_2
\nonumber\\
&\times& \langle \textbf{1}_x|
\Big{[}e^{-ik_{1}\cdot X_{1}^{\dag}(z_{1},\bar{z}_{1})}
(\bar{\partial_1} X_{\rm L}^{\nu}(\bar{z}_{1}))^{\dag}
(\partial_1 X_{\rm R}^{\mu}(z_{1}))^{\dag}\Big{]}
\nonumber\\
&\times& \Big{[} \partial_2 X_{\rm R}^{\mu'}(z_{2})
\bar{\partial_2} X_{\rm L}^{\nu'}(\bar{z}_{2})
e^{ik_{2}\cdot X_{2}(z_{2},\bar{z}_{2})}\Big{]}
|B\rangle^{(0)}\otimes|B\rangle^{({\rm osc})},
\label{Equ.3.6}
\end{eqnarray}
where the tensors
$\zeta_{(1)\mu\nu}$ and $\zeta_{(2)\mu\nu}$
show the polarizations of the outgoing and incoming
graviton states,
and $k_1$ and $k_2$ are their momenta, respectively.
In fact, scattering of a string
from a brane gives rise to the
recoil of the target brane too. This can be partly seen
via the difference of the vertical momenta of the
strings in the amplitude, i.e. $k^i_2 - k^i_1$.
This amplitude manifestly originates from two worldsheets
that are semi-infinite cylinders.

In terms of the complex
coordinates of the string worldsheet,
the equation of motion is
$\partial_z\partial_{\bar z}X^\mu(z ,{\bar z} )=0 $.
The solution of this equation for the closed string
obviously is
$X^\mu(z ,{\bar z} )=
X_{\rm L}^{\mu}(\bar{z})+X_{\rm R}^{\mu}(z)$,
with
\begin{eqnarray}
X_{\rm L}^{\mu}(\bar{z})&=&\frac{1}{2}x^{\mu}
-\frac{i}{2}\alpha'p^{\mu}\ln(\bar{z})
+i\sqrt{\frac{\alpha'}{2}}\sum_{n\neq 0}
\frac{\tilde{\alpha}^{\mu}_n}{n \bar{z}^{n}}~,
\nonumber\\
X_{\rm R}^{\mu}(z)&=&\frac{1}{2}x^{\mu}
-\frac{i}{2}\alpha'p^{\mu}\ln(z)
+i\sqrt{\frac{\alpha'}{2}}\sum_{n\neq 0}
\frac{\alpha^{\mu}_n}{n z^{n}}~.
\nonumber
\end{eqnarray}
Now, let us define the following operators
\begin{eqnarray}
\eta_{r}=-\sqrt{\frac{\alpha'}{2}}
\sum_{n\neq 0}^{\infty}\left(
\frac{k_{r}}{n}\cdot\frac{\alpha_{-n}}{\bar{z}_{r}^{n}}
\right) ,
\nonumber\\
\tilde{\eta}_{r}=-\sqrt{\frac{\alpha'}{2}}
\sum_{n\neq 0}^{\infty}\left(\frac{k_{r}}{n}\cdot
\frac{\tilde{\alpha}_{-n}}{z_{r}^{n}}\right)~,
\end{eqnarray}
with $r=1,2$. Thus, after a long calculation,
Eq. \eqref{Equ.3.6} takes the feature
\begin{eqnarray}
\mathcal{A}_{\rm G}&=&
\frac{\alpha'^2\kappa^2}{8\pi^3}
\;\zeta_{(1)\mu\nu}\zeta_{(2)\mu'\nu'}
\int\frac{{\rm d}^2 z_{1}}{\left|z_{1}\right|^{2}}
\int\frac{{\rm d}^2 z_2}{\left|z_{2}\right|^{2}}
\langle \textbf{1}_x|
\bigg{\{}e^{-ik_{1}\cdot x_{1}} \; |z_1|^{\alpha' k_1
\cdot p_1} \; e^{\eta_{1}+\tilde{\eta}_{1}}
\nonumber\\
&\times& \bigg{[} p_{2}^{\mu'}p_{2}^{\nu'}
\sum_{n=1}^{\infty}
\sum_{m=1}^{\infty}\left(\frac{\tilde{\alpha}^{\nu}_{n}
\alpha_{m}^{\mu}}{z_{1}^{-n}\bar{z}_{1}^{-m}}
+\frac{\tilde{\alpha}^{\nu}_{-n}
\alpha_{-m}^{\mu}}{z_{1}^{n}\bar{z}_{1}^{m}}
+\frac{\tilde{\alpha}^{\nu}_{n}
\alpha_{-m}^{\mu}}{z_{1}^{-n}\bar{z}_{1}^{m}}
+\frac{\tilde{\alpha}^{\nu}_{-n}
\alpha_{m}^{\mu}}{z_{1}^{n}\bar{z}_{1}^{-m}}\right)
\nonumber\\
&+&p_{1}^{\nu}p_{1}^{\mu}\sum_{n=1}^{\infty}
\sum_{m=1}^{\infty}\left(\frac{\alpha_{-n}^{\mu'}
\tilde{\alpha}^{\nu'}_{-m}}{z_{2}^{-n}\bar{z}_{2}^{-m}}
+\frac{\alpha_{n}^{\mu'}\tilde{\alpha}^{\nu'}_{m}}
{z_{2}^{n}\bar{z}_{2}^{m}}+\frac{\alpha_{n}^{\mu'}
\tilde{\alpha}^{\nu'}_{-m}}{z_{2}^{n}\bar{z}_{2}^{-m}}
+\frac{\alpha_{-n}^{\mu'}
\tilde{\alpha}^{\nu'}_{m}}{z_{2}^{-n}\bar{z}_{2}^{m}}
\right)\bigg{]}
\nonumber\\
&+& \bigg{[}\sum_{n=1}^{\infty}
\left(\frac{p_{1}^{\nu}\alpha^{\mu}_{n}}{\bar{z}_{1}^{-n}}+
\frac{p_{1}^{\nu}\alpha^{\mu}_{-n}}{
\bar{z}_{1}^{n}}+\frac{p_{1}^{\mu}\tilde{\alpha}^{\nu}_{n}}
{z_{1}^{-n}}+\frac{p_{1}^{\mu}\tilde{\alpha}^{\nu}_{-n}}
{z_{1}^{n}}\right)
\nonumber\\
&+&\sqrt{\frac{2}{\alpha'}}\sum_{n=1}^{\infty}
\sum_{m=1}^{\infty}
\left(\frac{\tilde{\alpha}^{\nu}_{n}
\alpha_{m}^{\mu}}{z_{1}^{-n}\bar{z}_{1}^{-m}}
+\frac{\tilde{\alpha}^{\nu}_{-n}
\alpha_{-m}^{\mu}}{z_{1}^{n}\bar{z}_{1}^{m}}
+\frac{\tilde{\alpha}^{\nu}_{n}
\alpha_{-m}^{\mu}}{z_{1}^{-n}\bar{z}_{1}^{m}}
+\frac{\tilde{\alpha}^{\nu}_{-n}
\alpha_{m}^{\mu}}{z_{1}^{n}\bar{z}_{1}^{-m}}
\right)\bigg{]}
\nonumber\\
&\times&\bigg{[}\sum_{n=1}^{\infty}
\bigg{(}\frac{p_{2}^{\nu'}\alpha^{\mu'}_{-n}}
{z_{2}^{-n}}+\frac{p_{2}^{\nu'}\alpha^{\mu'}_{n}}{z_{2}^{n}}
+ \frac{p_{2}^{\mu'}\tilde{\alpha}^{\nu'}_{-n}}{
\bar{z}_{2}^{-n}}+\frac{p_{2}^{\mu'}
\tilde{\alpha}^{\nu'}_{n}}{\bar{z}_{2}^{n}}\bigg{)}
\nonumber\\
&+&\sqrt{\frac{2}{\alpha'}}
\sum_{n=1}^{\infty}\sum_{m=1}^{\infty}
\left(\frac{\alpha_{-n}^{\mu'}
\tilde{\alpha}^{\nu'}_{-m}}{z_{2}^{-n}\bar{z}_{2}^{-m}}
+\frac{\alpha_{n}^{\mu'}
\tilde{\alpha}^{\nu'}_{m}}{z_{2}^{n}\bar{z}_{2}^{m}}
+\frac{\alpha_{n}^{\mu'}
\tilde{\alpha}^{\nu'}_{-m}}{z_{2}^{n}\bar{z}_{2}^{-m}}
+\frac{\alpha_{-n}^{\mu'}
\tilde{\alpha}^{\nu'}_{m}}{z_{2}^{-n}\bar{z}_{2}^{m}}
\right)\bigg{]}
\nonumber\\
&\times& e^{ik_{2}\cdot x_{2}} \; |z_2|^{\alpha' k_2
\cdot p_2} \;   e^{\eta^\dagger_{2}
+\tilde{\eta}^\dagger_{2}}\bigg{\}}
|B\rangle^{(0)}\otimes|B\rangle^{({\rm osc})}~.
\label{Eq.3.8}
\end{eqnarray}

On the basis of the Appendix 7.A of the Ref. \cite{18},
and also using the oscillatory part of the
boundary state, i.e. \eqref{2.4}, we obtain the relation
\begin{eqnarray}
\langle \textbf{1}_x|e^{\eta_{1}
+\tilde{\eta}_{1}}e^{\eta_{2}^{\dag}
+\tilde{\eta}_{2}^{\dag}}|B\rangle^{\rm (osc)}
= \sqrt{-\det M} \exp \left[-\frac{\alpha'}{2}T
\sum_{n=1}^{\infty} \frac{1}{n}
\left( \bar{z}_1^n z_2^n + z_1^n \bar{z}_2^n \right)
\right],
\label{Equ.3.9}
\end{eqnarray}
where $T$ has an expression in terms of the
energies and momenta of the incoming and outgoing
strings, i.e. $T=-k_1 \cdot k_2=E_1 E_2 -{\boldsymbol k_1}
\cdot {\boldsymbol k_2}$.
The scattering of strings from a D-brane provides a
reliable key for extracting some fundamental quantities
such as the D-brane thickness. Thus, the exponential
part of Eq. \eqref{Equ.3.9}, which is a factor of the
scattering amplitude, reveals the
characteristic length of the
system. This length clearly has the order $\sqrt{\alpha'}$.
Precisely, this length manifests that
the effective thickness of
the target brane, observed with the graviton state
probe, is of the order of the string length.
Besides, the exponential factor clarifies that
this thickness increases with the energies of the
incident and reflected gravitons.
The brane thickness of the order $\sqrt{\alpha'}$
may be considered as a ``halo''
of the attached open strings to the brane \cite{11}.
This result is in contrast with
the point particle scattering in quantum field
theory, where the amplitude decreases
as a power of energy. In fact, scattering amplitudes with
the exponential damping form
(damping with increasing the energies) and the Regge
structure are a general characteristic of all D-branes
\cite{11}. This damping behavior reflects the extended
nature of the D-branes and strings.

Now combine Eqs. \eqref{2.3}, \eqref{Eq.3.8}
and \eqref{Equ.3.9}, and also apply
the condition \( k^\mu \mathcal\zeta_{\mu\nu} = 0 \)
for the graviton. After a very heavy
calculation, the amplitude takes the form
\begin{align}
    \mathcal{A}_{\rm G} &= \sqrt{-\det {M}}
    \left(\frac{\alpha'\kappa^2 T_p}{8\pi^3}\right)
    (2\pi)^{p+1} \delta^{(p+1)}(k_1^\alpha - k_2^\alpha)
    \Bigg(\prod_{j=p+1}^{25}
    e^{-i(k_1^j - k_2^j) y_j}\Bigg)
\Bigg\{-\frac{\alpha'}{2}\zeta_{(1)\mu\nu} S^{\mu\nu}
\nonumber\\
    &\times \zeta_{(2)ij}
    (k_1^i - k_2^i)(k_1^j - k_2^j) \int d^2 z_1
\int d^2 z_2 \,\frac{[(1 -\bar z_1 z_2)
(1 - z_1\bar z_2)]^{\alpha' T / 2}}
    {{z_2\bar z_2(1 - z_1\bar z_1 )^2}}
\prod_{i=p+1}^{25}
    {|z_2|}^{\alpha' k_{2i}(k_1^i - k_2^i)}
\nonumber\\
    &+ \zeta_{(1)\mu\nu} \zeta_{(2)\mu'\nu'}
    S^{\mu\nu} S^{\mu'\nu'}
    \int d^2 z_1 \int d^2 z_2 \,
    \frac{[(1 -\bar z_1 z_2)
(1 - z_1\bar z_2)]^{\alpha' T / 2}}
    {(1 - z_1\bar z_1 )^2 (z_2\bar z_2 - 1)^2}
\prod_{i=p+1}^{25}
    {|z_2|}^{\alpha' k_{2i}(k_1^i - k_2^i)}
\nonumber\\
    &+ \zeta_{(1)\mu\nu} \zeta_{(2)\mu'\nu'}
    S^{\mu\nu} S^{\mu'\nu'}
    \int d^2 z_1 \int d^2 z_2 \,
    \frac{[(1 -\bar z_1 z_2)
(1 - z_1\bar z_2)]^{\alpha' T / 2}}
    {(z_2- z_1)^2 (\bar z_2 - \bar z_1)^2}
\prod_{i=p+1}^{25}
    {|z_2|}^{\alpha' k_{2i}(k_1^i - k_2^i)}
\nonumber\\
    &+ \zeta_{(1)\mu\nu} \zeta^{\mu\nu}_{(2)}
\int d^2 z_1 \int d^2 z_2 \, \frac{[(1 -\bar z_1 z_2)
(1 - z_1\bar z_2)]^{\alpha' T / 2}}
    {(1 - \bar z_1 z_2)^2 (1 - z_1\bar z_2 )^2}
\prod_{i=p+1}^{25} {|z_2|}^{\alpha' k_{2i}(k_1^i - k_2^i)}
    \Bigg\}.
    \label{Eq.3.10}
\end{align}

Note that the derivation of this equation
generally is on the basis of the quantum mechanical
methods, specially we employed the commutation relations
$[\alpha^\mu_m , \alpha^\nu_n]=
[{\tilde \alpha}^\mu_m , {\tilde \alpha}^\nu_n]
=m\eta^{\mu\nu}\delta_{m+n,0}$ and
$[x^\mu , p^\nu]=i\eta^{\mu\nu}$. Besides,
some techniques of the Appendix 7.A of Ref. \cite{18}
have been used. We should say that the
condition \( k^\mu \mathcal\zeta_{\mu\nu} = 0 \)
eliminated many factors.
The delta-function obviously imposes that
the incoming and outgoing states should have equal
tangential momenta. Otherwise, the amplitude vanishes.

Let us choose appropriate locations for the vertex
operators, i.e. $z_1 = i y$ and
$z_2 = i$ (e.g., see Refs.~\cite{11, 36, 37}).
In addition, for receiving a nontrivial amplitude we
consider \( k_1^{\alpha}= k_2^{\alpha}\).
Thus, we obtain the final expression
for the scattering amplitude

\begin{align}
\mathcal{A}_{\rm G}&=\sqrt{-\det M}\,
\frac{\alpha' \kappa^{2} T_p\;V_{p+1}}{2\pi^3}
\left(\prod_{j=p+1}^{25} e^{- i (k_1^j - k_2^j) y_j}
\right) \Bigg\{ \Bigg[\frac{\alpha'}{2}
\zeta_{(1)\mu\nu} S^{\mu\nu} \zeta_{(2)ij}
(k_1^i - k_2^i)(k_1^j - k_2^j)
\nonumber\\
&+ \frac{1}{12}\,\zeta_{(1)\mu\nu} \zeta_{(2)\mu'\nu'}
S^{\mu\nu} S^{\mu'\nu'} \Bigg]
\frac{1}{\Gamma(1-\alpha' T)
\sin(\pi \alpha' T)}\left(\sum_{n=0}^{\infty}
\frac{(-1)^{\textstyle (n+1)} \, \, \, \,
\Gamma(n + 1)}{\Gamma(\alpha' T + n + 1)}\right)
\nonumber\\
&\quad  + \Big[ \zeta_{(1)\mu\nu} \zeta_{(2)\mu'\nu'}
S^{\mu\nu} S^{\mu'\nu'} + \zeta_{(1)\mu\nu}
\zeta_{(2)}^{\mu\nu}\Big]\frac{\alpha' T}{
(1-\alpha' T)(2-\alpha' T)}\Bigg\},
\label{Eq.3.11}
\end{align}
where \( V_{p+1} =(2\pi)^{p+1}\,
\delta^{(p+1)}\!\big(0\big)\ \)
is the D$p$-brane worldvolume.

Physically, the vanishing of the amplitude
under the special conditions $\zeta_{(1)\mu\nu}
\zeta^{\mu\nu}_{(2)}=0$ and $\zeta_{(1)\mu\nu}
S^{\mu\nu}=0$ corresponds to a dynamical decoupling
of graviton mode whose polarization tensor
is orthogonal to the background tensor $S_{\mu\nu}$.
In the context of the DBI effective description,
this implies the absence of graviton-brane
interaction for this specific mode at the tree level.

Now consider a special total field strength
${\mathcal{F}}_{\alpha \beta}$ and special
polarization tensors which satisfy the conditions
$\zeta_{(1)\mu\nu}\;\zeta_{(2)}^{\mu\nu} =
\zeta_{(1)\mu\nu}\;S^{\mu\nu}=0$.
Therefore, the scattering amplitude for
this setup vanishes. This implies that,
for the dressed D$p$-brane with the
foregoing total field strength,
these kinds of gravitons cannot be
simultaneously presented in the scattering system
as the incoming and outgoing states.

\subsection{The zero slope limit of the amplitude}

Now we employ the zero slope limit $\alpha' \to 0 $
to the scattering amplitude.
The explicit form of the D$p$-brane
tension in the $d$-dimensional spacetime is
\begin{eqnarray}
T_p = \frac{\sqrt{\pi}}{2^{(d-10)/4}\; \kappa \ } \,
\left( 4\pi^2 \alpha' \right)^{(d-2p-4)/4} .
\nonumber
\end{eqnarray}
Hence, the zero slope limit of the amplitude, in
the 26-dimensional spacetime, possesses the feature
\begin{align}
\mathcal{A}_{\rm G}\big{|}_{\alpha' \to 0}
& \approx   \sqrt{-\det {M}}\;
\frac{g_sV_{p+1}}{16}\, (2\pi)^{(11-p)}
(\alpha')^{(15 - p)/2}
\nonumber\\
&\times  \left( \prod_{j=p+1}^{25}
e^{- i (k_1^{j}-k_2^{j}) y^j} \right)
\zeta_{(1)\mu\nu}S^{\mu\nu} \;
\Bigg\{-\frac{\zeta_{(2)\mu'\nu'} S^{\mu'\nu'}}{6\, T }
\nonumber\\
&- \alpha' \Bigg[ \frac{\zeta_{(2)ij} (k_1^{i}-k_2^{i})
(k_1^{j}-k_2^{j}) }{T }+\frac{ (\ln 2)\,
\zeta_{(2)\mu'\nu'} S^{\mu'\nu'} }{6}
\Bigg]\Bigg\}.
\end{align}

For the D($p$)-branes with $
0 \leq p\leq 14$ the limit of the
amplitude is very small. Thus, the lower dimensional
branes induce negligible zero slope limits.
For the D(15)-brane we receive
\begin{align}
\mathcal{A}_{\rm G}\big{|}^{p=15}_{\alpha' \to 0}
& \approx \sqrt{-\det {M}}\;
\frac{g_s V_{15+1}}{256 \pi^4}\left( \prod_{j=16}^{25}
e^{- i (k_1^{j}-k_2^{j}) y^j} \right)\;
\zeta_{(1)\mu\nu} S^{\mu\nu}
\Bigg\{-\frac{ \zeta_{(2)\mu'\nu'} S^{\mu'\nu'}}{6\, T }
\nonumber\\
& -\alpha' \Bigg[ \frac{ \zeta_{(2)ij} (k_1^{i}-k_2^{i})
(k_1^{j}-k_2^{j}) }{T }+\frac{ (\ln 2)\,
\zeta_{(2)\mu'\nu'} S^{\mu'\nu'} }{6}
\Bigg]\Bigg\}. \label{Eq. 3.13}
\end{align}
The first term is independent of $\alpha'$,
and represents
the scattering of a point-like graviton from the
D(15)-brane. The second term is proportional to
$\alpha'$, and indicates the first stringy correction
of this amplitude.

As seen in the above expansion, for $p \leq 14$,
the amplitude is suppressed in the $\alpha' \to 0$ limit,
indicating that the scattering process is intrinsically
stringy and vanishes in the strict point-particle limit.
In contrast, for the D$(15)$-brane, the leading term is
independent of $\alpha'$ and successfully reproduces
the classical point-particle scattering.
The higher-order terms in the expansion thus represent
the leading stringy corrections to this classical behavior.

\subsection{Relation to the DBI effective action}

The low-energy expansion of the graviton-brane scattering
amplitude provides a direct
connection with the effective worldvolume theory
describing the dressed D$p$-brane.
Specifically, the appearance of the overall determinant
factor $\sqrt{- \det M}$ in the
scattering amplitude, manifests
the Dirac-Born-Infeld (DBI) structure
of the brane effective action.
Assuming a constant dilaton background which is
absorbed into the D$p$-brane tension
$T_p$, the lowest-order DBI action is given by
\begin{equation}
S_{\rm DBI} = -T_p \int d^{p+1}\xi\,
\sqrt{-\det\!\left( \eta_{\alpha\beta} -
\mathcal{F}_{\alpha\beta} \right)}. \label{Eq. 3.15}
\end{equation}

For the low-energy expansion displayed in
Eq.~(\ref{Eq. 3.13}) which corresponds to the case $p=15$,
the leading-order term is independent of $\alpha'$
and describes the scattering of a
point-like graviton from the dressed D(15)-brane.
This leading contribution is compatible
with the tree-level gravitational interaction
generated by the lowest-order DBI effective
action.

The subleading terms in the $\alpha'$ expansion
represent genuine stringy corrections
that are not captured by the lowest-order
DBI action alone. Consequently, the low-energy
effective action of the brane must be supplemented
by higher-derivative interactions:
\begin{equation}
S_{\rm eff} = S_{\rm DBI} +
\sum_{n \geq 1} \alpha'^n \int
d^{p+1}\xi \, \mathcal{L}^{(n)},
\end{equation}
where the Lagrangian densities $\mathcal{L}^{(n)}$
consist of higher-order operators
constructed from the spacetime curvature,
the gauge-invariant field $\mathcal{F}_{\alpha\beta}$,
and their covariant derivatives. The tensor structure
of the amplitude suggests that the
first-order corrections may be schematically parameterized
by terms of the form
\begin{equation}
\mathcal{L}^{(1)}= c_1 R
+ c_2 R_{\alpha\beta} \mathcal{F}^{\alpha\gamma}
\mathcal{F}^{\beta}{}_{\gamma}
+ c_3 R_{\alpha\beta\gamma\delta}
\mathcal{F}^{\alpha\beta} \mathcal{F}^{\gamma\delta} +
c_4 (\nabla \mathcal{F})^2 + \cdots,
\end{equation}
where $\{c_i\}$ are coefficients that would,
in principle, be determined by matching the
low-energy expansion of the string scattering
amplitude with the corresponding amplitude
that is computed from this effective field theory.

Although the explicit evaluation of these
coefficients is beyond the scope of this work,
the low-energy expansion obtained here - particularly
the first-order $\alpha'$ correction
in Eq.~(\ref{Eq. 3.13}) - provides an
essential string-theoretic
input for such a matching analysis. Therefore,
the graviton scattering amplitude, that was computed
in this paper, serves as a systematic tool for
constructing the low-energy effective action
and identifying the stringy-induced modifications
of the gravitational couplings of the dressed D$p$-brane.

\section{Beta functions and conformal
invariance}

As pointed out by Callan {\it et al}
\cite{21}, the requirement of the worldsheet conformal
invariance is equivalent to the vanishing of
the beta functions.
This condition precisely generates the spacetime
equations of motion for the background fields.
For the open string sector, the vanishing of
the gauge field beta function, $\beta_A^\mu = 0$,
corresponds to the equation of motion which
is derived from the Dirac-Born-Infeld
(DBI) effective action.

To extract the D$p$-brane properties and the coefficients
of the higher-derivative corrections from our
calculated graviton scattering amplitude, it
is instructive to review this correspondence.
Let us consider the tree-level DBI action,
i.e., Eq. (\ref{Eq. 3.15}) for a D$p$-brane.
In the general formulation of the DBI effective
action, also there is an overall factor $e^{-\phi/2}$
\cite{21}.
Throughout this work, we assume a constant dilaton
background, $\nabla\phi=0$, so that $e^{-\phi/2}$
becomes an overall constant and can be absorbed into
the D$p$-brane tension $T_p$. Therefore, without loss of
the generality, we use the simplified form of
the DBI action, i.e., Eq. (\ref{Eq. 3.15})
with $ F_{\alpha\beta} = \partial_\alpha A_\beta -
\partial_\beta A_\alpha$.

Assuming a constant Kalb-Ramond
background field $B_{\alpha\beta}$, the variation of
the action with respect to the gauge field becomes
\begin{eqnarray}
\delta S &=& -T_p \int d^{p+1}\xi \sqrt{-\det M}
(M^{-1})^{[\beta\alpha]}
\partial_\alpha(\delta A_\beta).
\nonumber
\end{eqnarray}
Since the field strength $F_{\alpha\beta}$ is antisymmetric,
only the antisymmetric part of the inverse matrix,
$(M^{-1})^{[\beta\alpha]}$, contributes to the variation.
Integrating by parts and dropping the boundary terms,
we obtain the equation of motion for the gauge field
\begin{equation}
\partial_\alpha \left[ \sqrt{-\det M}
(M^{-1})^{[\alpha\beta]} \right] = 0.
\label{eq4.1}
\end{equation}

Following Ref.~\cite{21}, the generalized
open-string beta function is given by
\footnote{Although the boundary interaction in
Eq. (\ref{Eq. 2.1}) is written in terms of the parameter
$\sigma$,
whereas Ref.~\cite{21} employs the parameter
$\tau$, this difference purely is a choice of
the boundary parametrization. The renormalization
analysis depends only on the tangent
derivative to the worldsheet boundary,
and therefore replacing $\partial_\tau$ by
$\partial_\sigma$ leaves the structure of
the beta function
unchanged. Consequently, the generalized beta
function, obtained by Callan et al,
can be directly adapted to the present
convention after replacing the gauge-invariant
combination
$\mathcal{F}_{\alpha\beta}=F_{\alpha\beta}-
B_{\alpha\beta}$.}
\begin{equation}
\beta^{(A)}_\mu =
\left[g-(F-B)^2\right]^{-1}_{\lambda\nu}
\nabla^{\nu}(F-B)_{\mu}{}^{\lambda}
+\frac{1}{2}(F-B)_{\mu\nu}
H^{\nu\lambda\rho}
\left[
\frac{F-B}{g-(F-B)^2}
\right]_{\lambda\rho}
+\frac{1}{2}\nabla^{\nu}\phi\,(F-B)_{\mu\nu}.
\end{equation}
In the present work, the dilaton and Kalb-Ramond fields
are constant and the spacetime is flat, so that
$H_{\alpha\beta\gamma}=0$.
Thus, the second and third terms are zero,
and vanishing the generalized beta function reduces to the
Born-Infeld equation of motion (\ref{eq4.1}),
\begin{equation}
\beta^{(A)}_\alpha = \left[\left(I-\mathcal{F}^2
\right)^{-1}\right]^\gamma_{\alpha}
\label{beta}
\nabla^\beta
\mathcal{F}_{\beta\gamma} \\
= \left[(MN)^{-1}\right]_{\alpha}^{\ \gamma}
\nabla^\beta
\mathcal F_{\beta\gamma}.
\end{equation}
Precisely, $\beta^{(A)}_\alpha=0$ is equivalent to the
extremization of the effective action, i.e.,
$\delta S_{\mathrm{DBI}}/\delta A_\alpha=0$.

The graviton-brane
scattering amplitude, computed in this paper, inherently
contains information about the stringy and
higher-derivative corrections to the lowest-order
effective action. By expanding our amplitude in powers
of the string scale $\alpha'$ and comparing the S-matrix
elements with those derived from an effective field theory,
one can systematically extract the exact coefficients
of the modified DBI action in the presence of both
Kalb-Ramond field and $U(1)$ gauge potential.

\section{Conclusions}

We computed the tree-level scattering
amplitude of the graviton state from a static
D$p$-brane in the presence of the Kalb-Ramond
background field and a \(U(1)\) internal gauge potential.
We applied the boundary state and operator
formalisms in the context of the bosonic string
theory. The scattering
amplitude was calculated by computing the
correlation function of the vertex operators,
associated with the incoming and outgoing gravitons.
The scattering amplitude drastically depends on the
parameters of the setup, i.e.,
$\{F_{\alpha \beta} \;, B_{\alpha \beta}\; ;
\zeta_{(1)\mu\nu}\;, \zeta_{(2)\mu\nu}\; ;
k^\mu_1\;,\;k^\mu_2\; ; p\}$.
By adjusting these variables, the value of the
amplitude may be accurately adjusted to any desirable value.

We saw that the characteristic length
of the system (effective thickness of the target brane)
has the order $\sqrt{\alpha'}$. This thickness increases
with the energy of the probe.
Besides, we demonstrated that if the total field strength
and the polarization
tensors of the incident and reflected gravitons
satisfy the conditions
$\zeta_{(1)\mu\nu}\;\zeta_{(2)}^{\mu\nu} =
\zeta_{(1)\mu\nu}\;S^{\mu\nu}=0$, such gravitons
cannot be simultaneously presented in this
given setup.
In addition, we computed the zero slope limit of the
amplitude. For the branes with the dimensions
$p= 0, 1, \cdots , 14$ the limit of
the amplitude goes to zero. For the D(15)-brane, the limit
acquired two parts. One part completely is independent
of the string length scale, which represents the point
like graviton scattering. The other portion is
proportional to $\alpha'$, which exhibits the first
stringy improvement.

We further showed that, for constant dilaton and
Kalb-Ramond field and also flat spacetime,
the vanishing of the generalized open string
beta function is equivalent to the DBI equation of motion.
Consequently, the low energy expansion of
the graviton-brane scattering amplitude provides
a systematic method for extracting higher derivative
corrections to the DBI action.
More specifically, the overall factor $\sqrt{-\det M}$
in the amplitude explicitly reflects the DBI
structure of the effective worldvolume
theory of the dressed D$p$-brane.

The $\alpha'$-independent
leading contribution for the D(15)-brane
is consistent with the tree-level gravitational
interaction that is generated by the lowest-order DBI action.
However, the subleading terms represent the genuine stringy
corrections that cannot be captured by
the lowest order DBI action alone.

Finally,
our graviton-brane setup naturally is connected
to two broader frameworks which can be explored
in future works. First, in the context
of non-commutative geometry, the effective
field strength $\mathcal{F}_{\alpha\beta}=
F_{\alpha\beta}-B_{\alpha\beta}$ induces
a non-commutative geometry on the D-brane \cite{38}.
Since $\mathcal{F}_{\alpha\beta}$ directly
is entered to the boundary state, the computed
amplitude may be served as a tool to
probe graviton interactions in such
non-commutative backgrounds. Second, regarding
string cosmology and the brane inflation scenarios,
the dressed D-brane acts as a non-trivial
matter background. The amplitude that was derived
here describes the interaction of the bulk gravitons
with this background,
which are highly relevant to the gravitational
dynamics and the cosmological effective theories.

{\bf Acknowledgement:}

The authors would like to thank H.R. Daniali
for useful discussions and reading the paper.



\begin{thebibliography}{99}

\bibitem{1}
G.~D'Amico, R.~Gobbetti, M.~Kleban and M.~Schillo,
JHEP \textbf{01} (2015) 050.

\bibitem{2}
D.~Amati, M.~Ciafaloni and G.~Veneziano,
Phys. Lett. \textbf{B 197} (1987) 81.

\bibitem{3}
G.~D'Appollonio, P.~Di Vecchia, R.~Russo and G.~Veneziano,
JHEP \textbf{1011} (2010) 100.

\bibitem{4}
I.~R.~Klebanov and L.~Thorlacius,
Phys. Lett. \textbf{B 371} (1996) 51-56.

\bibitem{5}
M.~Frau, I.~Pesando, S.~Sciuto, A.~Lerda and R.~Russo,
Phys. Lett. \textbf{B 400} (1997) 52-62.

\bibitem{6}
B.~Craps,
\emph{D-branes and boundary states
in closed string theories}, Ph.D.\ thesis.

\bibitem{7}
M.~Billo, P.~Di Vecchia, M.~Frau, A.~Lerda,
I.~Pesando, R.~Russo and S.~Sciuto,
Nucl. Phys. \textbf{B 526} (1998) 199-228;
D. Kamani and E. Maghsoodi, Nucl.
Phys. {\bf B 942} (2019) 381-392.

\bibitem{8}
A.~Hashimoto and I.~R.~Klebanov,
Phys. Lett. \textbf{B 381} (1996) 437-445.

\bibitem{9}
M.~R.~Garousi and R.~C.~Myers,
Nucl. Phys. \textbf{B 475} (1996) 193-224.

\bibitem{10}
M.~Bershadsky and D.~Kutasov,
Nucl. Phys. \textbf{B 382} (1992) 213-228;

\bibitem{11}
A.~Hashimoto and I.~R.~Klebanov,
Nucl. Phys. \textbf{B Proc. Suppl. 55} (1997) 118-133.

\bibitem{12}
J.~Maharana,
Nucl. Phys. \textbf{B 896} (2015) 657-681.

\bibitem{13}
M.~Bianchi and P.~Teresi,
JHEP \textbf{1201} (2012) 161.

\bibitem{14}
S.~Hirano and Y.~Kazama,
Nucl. Phys. \textbf{B 499} (1997) 495-515.

\bibitem{15}
S.~Stieberger and T.~R.~Taylor,
Nucl. Phys. \textbf{B 903} (2016) 104-117.

\bibitem{16}
D.~Tong, JHEP \textbf{0602} (2006) 030.

\bibitem{17}
Y.~Hikida, H.~Takayanagi and T.~Takayanagi,
JHEP \textbf{0304} (2003) 032.

\bibitem{18}
M.~B.~Green, J.~H.~Schwarz and E.~Witten,
``Superstring Theory Vol. 1: 25th Anniversary Edition,''
Cambridge University Press, 2012.

\bibitem{19}
P.~Di Vecchia, A.~Liccardo, R.~Marotta and F.~Pezzella,
Int. J. Mod. Phys. \textbf{A 20} (2005) 4699-4796.

\bibitem{20}
C.~Bachas,
Phys. Lett. \textbf{B 374} (1996) 37-42.

\bibitem{21}
C.~G.~Callan, C.~Lovelace,
C.~R.~Nappi and S.~A.~Yost,
Nucl. Phys. \textbf{B 308} (1988) 221-284;
Nucl. Phys. \textbf{B 288} (1987) 525-550.

\bibitem{22}
M.~B.~Green and M.~Gutperle,
Nucl. Phys. \textbf{B 476} (1996) 484-514.

\bibitem{23}
Michael B. Green and Paul Wai, Nucl. Phys.
\textbf{B 431} (1994) 131-172.

\bibitem{24}
M.~Li, Nucl. Phys. \textbf{B 460} (1996) 351-361.

\bibitem{25}
T.~Kitao, N.~Ohta and J.~G.~Zhou,
Phys. Lett. \textbf{B 428} (1998) 68-74.

\bibitem{26}
P.~Di Vecchia, M.~Frau, I.~Pesando,
S.~Sciuto, A.~Lerda and R.~Russo,
Nucl. Phys. \textbf{B 507} (1997) 259-276.

\bibitem{27}
M.~Bertolini, P.~Di Vecchia, M.~Frau,
A.~Lerda and R.~Marotta,
Nucl. Phys. \textbf{B 621} (2002) 157-178.

\bibitem{28}
M.~Frau, A.~Liccardo and R.~Musto,
Nucl. Phys. \textbf{B 602} (2001) 39-60.

\bibitem{29}
H. Arfaei and D. Kamani, Nucl. Phys. \textbf{B 561}
(1999) 57-76;
F. Safarzadeh-Maleki and D. Kamani,
Phys. Rev. \textbf{D 90} (2014) 107902;
E.~Maghsoodi and D.~Kamani,
Nucl. Phys. B \textbf{922}, 280-292 (2017);
H. Daniali and D. Kamani, Eur. Phys. J. \textbf{C 82}
(2022) 867;
D. Kamani, Phys. Lett. \textbf{B 487} (2000) 187-191;
S. Teymourtashlou and D. Kamani, Eur. Phys. J.
\textbf{C 81} (2021) 761;
H. Daniali and D. Kamani, Nucl. Phys. \textbf{B 975}
(2022) 115683;
D. Kamani, Eur. Phys. J. \textbf{C 26} (2002) 285-291;
N.~Barghi-Janyar and D.~Kamani,
Eur. Phys. J. C \textbf{83}, no.8, 716 (2023);
H. Daniali and D. Kamani, JHEP \textbf{01}
(2025) 079.

\bibitem{30}
F.~Hussain, R.~Iengo and C.~Nunez,
Nucl. Phys. \textbf{B 497} (1997) 205-235.

\bibitem{31}
C.~G.~Callan and I.~R.~Klebanov,
Nucl. Phys. \textbf{B 465} (1996) 473-486.

\bibitem{32}
O.~Bergman, M.~R.~Gaberdiel and G.~Lifschytz,
Nucl. Phys. \textbf{B 509} (1998) 194-215.

\bibitem{33}
S.~Gukov, I.~R.~Klebanov and A.~M.~Polyakov,
Phys. Lett. \textbf{B 423} (1998) 64-70.

\bibitem{34}
M.~Billo, P.~Di Vecchia and D.~Cangemi,
Phys. Lett. \textbf{B 400} (1997) 63-70.

\bibitem{35}
C.~G.~Callan, C.~Lovelace, C.~R.~Nappi and S.~A.~Yost,
Nucl. Phys. \textbf{B 293} (1987) 83.

\bibitem{36}
D. Lust and S. Theisen, ``{\it Lectures on String
Theory}'', Springer-Verlag (1989).

\bibitem{37}
D.~Friedan, E.~Martinec and S.~Shenker,
Nucl. Phys. \textbf{B 271} (1986) 93-165.

\bibitem{38}
N.~Seiberg and E.~Witten,
JHEP \textbf{09}, 032 (1999).


\end{thebibliography}
\end{document}